\documentclass[aps,prd,reprint,superscriptaddress,amsmath,amssymb,floatfix,nofootinbib]{revtex4-2}

\usepackage[T1]{fontenc}
\usepackage[utf8]{inputenc}
\usepackage{lmodern}
\usepackage{microtype}
\usepackage{mathtools}
\usepackage{tikz}
\usetikzlibrary{arrows.meta,calc}
\usepackage[colorlinks=true,allcolors=blue]{hyperref}

\colorlet{figblue}{blue!65!black}
\colorlet{figred}{red!72!black}
\colorlet{figorange}{orange!85!black}
\colorlet{figgreen}{green!42!black}
\colorlet{figsurf}{black!6}
\tikzset{
  fig/.style={line join=round,line cap=round,font=\small},
  mesh/.style={draw=black!38,line width=0.45pt},
  outline/.style={draw=black!85,line width=0.9pt},
  seam/.style={draw=figred,line width=0.9pt,dash pattern=on 2.6pt off 2pt,line cap=butt},
  flow/.style={-{Stealth[length=2.6mm,width=2mm]},line width=0.9pt,draw=black!80},
  panel/.style={font=\normalsize},
  idx/.style={font=\footnotesize,inner sep=1.5pt},
  pics/ins/.style={code={\draw[#1,line width=1.1pt] (-0.11,-0.11) -- (0.11,0.11) (-0.11,0.11) -- (0.11,-0.11);}}
}
\newcommand{\R}{\mathbb{R}}
\newcommand{\C}{\mathbb{C}}
\newcommand{\cA}{\mathcal{A}}
\newcommand{\Det}{\operatorname{Det}}
\newcommand{\Tr}{\operatorname{Tr}}
\newcommand{\tr}{\operatorname{tr}}
\newcommand{\Bh}{\hat B}
\newcommand{\one}{\mathbf{1}}

\makeatletter
\g@addto@macro\normalsize{%
  \setlength\abovedisplayskip{5pt plus 1.5pt minus 2pt}%
  \setlength\belowdisplayskip{5pt plus 1.5pt minus 2pt}%
  \setlength\abovedisplayshortskip{2pt plus 1pt}%
  \setlength\belowdisplayshortskip{4pt plus 1pt minus 1pt}}
\makeatother
\usepackage{etoolbox}
\makeatletter
\patchcmd\section{0.8cm \@plus1ex \@minus .2ex}{14pt \@plus2pt \@minus2pt}{}{\typeout{PATCHFAIL1}}
\patchcmd\section{0.5cm}{7pt}{}{\typeout{PATCHFAIL2}}
\patchcmd\subsection{.8cm \@plus1ex \@minus .2ex}{11pt \@plus2pt \@minus2pt}{}{\typeout{PATCHFAIL3}}
\patchcmd\subsection{.5cm}{6pt}{}{\typeout{PATCHFAIL4}}
\makeatother
\begin{document}

\title{Surface exponent, Cayley's hyperdeterminant and strings}

\author{Ilmar Gahramanov}
\email{ilmar.gahramanov@bogazici.edu.tr}
\affiliation{Department of Physics, Bo\u{g}azi\c{c}i University, 34342 Bebek, Istanbul, T\"urkiye}
\affiliation{Center for Mathematics and its Applications, Khazar University, Mehseti St. 41, AZ1096, Baku, Azerbaijan}

\begin{abstract}
We study Akhmedov's surface exponent for a semisimple lattice topological field theory. We show that an arbitrary cyclic perturbation of the faces contributes only through a central element of the algebra. This determines the differential equation for the exponent and relates the face and edge prescriptions. For $2\times2\times2$ tensors we obtain an analog of $\det e^A=e^{\tr A}$ for Cayley's hyperdeterminant, and for larger tensors the same identity holds for a normalized Hessian. We apply these results to Duff's hypermatrix, formed by the derivatives of a string embedding. For tensile strings it is a surface exponent in a moving frame. Nonrelativistic strings are obtained by expanding around such an exponent, and null strings by its contraction to the dual numbers.
\end{abstract}

\maketitle

\section{Introduction}

The path-ordered exponential of a non-abelian connection is one of the basic objects of gauge theory. It is natural to ask for its two-dimensional analog, i.e.\ a surface-ordered exponential of a non-abelian two-form field. This problem appears in higher gauge theory \cite{Girelli:2003ev,Baez:2005qu,Schreiber:2008kcv}, in the loop-space approach to the six-dimensional $(2,0)$ theory \cite{Gustavsson:2005fp,Gustavsson:2026qfs}, in lattice proposals for non-abelian tensor gauge theory \cite{Rey:2010uz}, and in an approach based on non-commutative two-dimensional integrals \cite{Suprun:2024lkc}.

In 2005 Akhmedov proposed \cite{Akhmedov:2005tn} to build the surface ordering from a matrix with three indices. One puts the weight
\begin{equation}
I_{ijk}+\frac{B_{ijk}}{M}
\end{equation}
on every face of a triangulated surface with $M$ faces, contracts the indices on the edges with a bilinear form $\kappa^{ij}$, and takes the limit $M\to\infty$. The limit does not depend on the triangulation if $I$ and $\kappa$ satisfy the relations of the lattice topological field theory of Fukuma, Hosono and Kawai \cite{Fukuma:1993hy}. For commutative algebras the resulting exponent is essentially abelian \cite{Akhmedov:2005zi}. In \cite{Akhmedov:2005pv} Akhmedov derived a differential equation for the exponent and argued that perturbations of the edges and of the faces are equivalent.

Earlier results explain why central elements enter this problem. In lattice topological field theory the physical states on a circle are identified with the center of the algebra. Carneiro da Cunha and Teotonio-Sobrinho \cite{CarneirodaCunha:1997rf} studied deformations which preserve the flip move at every triangle area and obtained exponential evolution generated by central elements. Baez \cite{Baez:1999bd} considered arbitrary perturbations of spin foam vertex amplitudes in a dilute gas limit, where separated insertions give an exponential series. In Akhmedov's prescription the weight $I+B/M$ need not satisfy the flip relation at finite $M$. It is therefore natural to ask which central element is induced by an arbitrary cyclic $B$.

In this work, we answer this question. For regular triangulations, where the vertex degrees grow slower than $M$, the central element is given by the map
\begin{equation}
 B\longmapsto b_B=B^{ijk}\phi_k\phi_j\phi_i
 \longmapsto z_B=\pi_Z(b_B),
\end{equation}
where $\phi_i$ is a basis of the algebra and $\pi_Z$ is the projection to its center. This identifies the source in Akhmedov's differential equation and relates the edge and face prescriptions. The diamond-type graphs of \cite{Akhmedov:2005tn}, where a positive fraction of the triangles meets at one vertex, are considered in Appendix~\ref{sec:diamond}.

The closed form of the exponent leads to an analog of $\det e^A=e^{\tr A}$, in which the determinant is replaced by Cayley's hyperdeterminant \cite{Cayley:1845}, see also \cite{Gelfand:1994,Dolotin:2006zr}. For $2\times2\times2$ hypermatrices we obtain the identity
\begin{equation}
\Det E^{\Bh}=\Det(I)\,e^{2\Tr_I\Bh},\qquad
\Det(I)=(\det\kappa)^3,
\label{eq:mainintro}
\end{equation}
where $\Tr_I\Bh=B^{ijk}I_{kji}$ is the linear term of the expansion of the exponent. A different analog of $\log\det=\tr\log$, for resultants of non-linear maps, was obtained by Morozov and Shakirov \cite{Morozov:2008ktv}. For $N\times N\times N$ hypermatrices with $N\geq3$ the hyperdeterminant of the exponent vanishes. The identity nevertheless extends to every $N\geq2$, including non-commutative algebras, if the hyperdeterminant is replaced by a normalized Hessian with the same transformation law.

In string theory the hyperdeterminant appears in the work of Duff \cite{Duff:2006uz,Duff:2006ev}, where the Nambu-Goto Lagrangian in signature $(2,2)$ is written as the square root of a hyperdeterminant. The components of the corresponding hypermatrix are the first derivatives of the string embedding. We show that at a generic point of the worldsheet it is equivalent to the structure tensor of one of the algebras
\begin{equation}
\cA_\zeta=\R[x]/(x^2-\zeta),\qquad \zeta\in\R.
\end{equation}
The cases $\zeta>0$, $\zeta<0$ and $\zeta=0$ correspond to Lorentzian, Euclidean and null worldsheets, respectively. Thus the surface exponents of these algebras give a local description of the worldsheet. We use it for tensile strings, for the nonrelativistic string of Gomis and Ooguri \cite{Gomis:2000bd,Danielsson:2000gi} and for the null string \cite{Isberg:1993av}.

The rest of this paper is organized as follows. In Section~\ref{sec:tqft} we evaluate the surface exponent and relate the edge and face perturbations. In Section~\ref{sec:main} we derive the identity \eqref{eq:mainintro}, and in Section~\ref{sec:larger} we discuss its analogs for $N\geq3$. In Section~\ref{sec:NG} we consider tensile, nonrelativistic and null strings. We conclude with a few remarks and open problems in the last section. Diamond-type graphs and polynomial invariants are discussed in Appendices~\ref{sec:diamond} and \ref{app:polynomial}, respectively.

\section{Evaluation of the surface exponent}
\label{sec:tqft}

\subsection{Lattice setting}

We start by recalling the setting of \cite{Akhmedov:2005tn}. Let $I_{ijk}$ be a cyclic tensor and $\kappa_{ij}$ a non-degenerate symmetric bilinear form on an $N$-dimensional complex vector space. Indices are raised and lowered with $\kappa$. The conditions for triangulation independence found there read
\begin{equation}
I_{ij}{}^kI_{lk}{}^j=\kappa_{il},\qquad
I_{inl}I^n{}_{jk}=I_{ijn}I^n{}_{kl}.
\label{eq:conditions}
\end{equation}
For a closed oriented triangulation $T_M$ of genus $g$ with $M$ faces, the surface exponent is defined by the coefficientwise limit
\begin{equation}
\Tr E_g^{\Bh}=\lim_{M\to\infty}\prod_{T_M}\left(I+\frac BM\right).
\label{eq:defE}
\end{equation}
The tensor $B_{ijk}$ is also cyclic. We assume, as there, that two distinct triangles share at most one edge and that the maximal vertex degree $\Delta_M$ grows slower than $M$. We call such triangulations regular, and we use the same word for the amplitudes obtained from them.

The relations \eqref{eq:conditions} mean that $I_{ij}{}^k$ are the structure constants of a semisimple associative algebra $\cA$ with basis $\phi_i$ \cite{Fukuma:1993hy},
\begin{gather}
\phi_i\phi_j=I_{ij}{}^k\phi_k,\\
\kappa_{ij}=\varepsilon(\phi_i\phi_j),\qquad
I_{ijk}=\varepsilon(\phi_i\phi_j\phi_k),
\end{gather}
where $\varepsilon(x)=\tr_{\cA}L_x$ is the regular trace and $L_x$ is left multiplication by $x$. Write $\cA=\bigoplus_\alpha\mathrm{Mat}_{n_\alpha}(\C)$ with block identities $e_\alpha$. Then
\begin{equation}
\varepsilon(x)=\sum_\alpha n_\alpha\tr x_\alpha,\qquad N=\sum_\alpha n_\alpha^2.
\end{equation}
For the dual basis $\phi^i=\kappa^{ij}\phi_j$ one has
\begin{gather}
\sum_i\phi^i\phi_i=\one,\qquad
\sum_i\phi^i x\phi_i=\pi_Z(x),\nonumber\\
\pi_Z(x)=\sum_\alpha\frac{\tr x_\alpha}{n_\alpha}e_\alpha,
\label{eq:completeness}
\end{gather}
where $\pi_Z$ is the projection to the center $Z(\cA)$. The second relation states that the cylinder of the state sum is the projection to the center \cite{Lauda:2006mn}.

\subsection{Central insertions}

\begin{figure}[t]
\centering
\begin{tikzpicture}[fig]
  \begin{scope}
    \fill[figsurf] (0:1.4) \foreach \a in {60,120,...,300}{ -- (\a:1.4)} -- cycle;
    \foreach \a in {0,60,...,300}{\draw[mesh] (0,0) -- (\a:1.4) -- (\a+60:1.4);}
    \draw[draw=figblue,fill=blue!22,line width=0.9pt] (0,0) -- (0:1.4) -- (60:1.4) -- cycle;
    \node at (30:0.81) {$B$};
    \node[panel] at (0,-1.55) {(a)};
  \end{scope}
  \draw[flow] (1.7,0) -- (2.4,0);
  \begin{scope}[xshift=4.1cm]
    \fill[figsurf] (0:1.4) \foreach \a in {60,120,...,300}{ -- (\a:1.4)} -- cycle;
    \foreach \a in {0,60,...,300}{\draw[mesh] (0,0) -- (\a:1.4) -- (\a+60:1.4);}
    \draw[draw=figblue,fill=white,line width=0.9pt] (0,0) -- (0:1.4) -- (60:1.4) -- cycle;
    \fill[figblue] (0:0.7) circle (1.9pt) (60:0.7) circle (1.9pt) (30:1.212) circle (1.9pt);
    \node[idx,figblue] at (0.7,-0.24) {$i$};
    \node[idx,figblue] at (30:1.48) {$j$};
    \node[idx,figblue] at (0.13,0.74) {$k$};
    \node[panel] at (0.35,-1.55) {(b)};
  \end{scope}
  \draw[flow] (3.25,-1.75) -- (1.05,-2.85);
  \begin{scope}[yshift=-4.3cm]
    \draw[outline,fill=figsurf] (0,0) circle (1.4);
    \draw[seam] (0,0) circle (1.03);
    \draw[draw=figblue,fill=white,line width=0.9pt] (0,0) circle (0.48);
    \foreach \a/\t in {270/i,30/j,150/k}{
      \fill[figblue] (\a:0.48) circle (1.9pt);
      \node[idx,figblue] at (\a:0.74) {$\t$};}
    \node at (0,0) {$b_B$};
    \node[idx,figred,fill=figsurf] at (0,1.03) {$\pi_Z$};
    \node[panel] at (0,-1.75) {(c)};
  \end{scope}
  \node at (2.05,-4.3) {$=$};
  \begin{scope}[xshift=4.1cm,yshift=-4.3cm]
    \draw[outline,fill=figsurf] (0,0) circle (1.4);
    \pic at (0,0) {ins=figblue};
    \node[figblue] at (0,0.42) {$z_B$};
    \node[panel] at (0,-1.75) {(d)};
  \end{scope}
\end{tikzpicture}
\caption{(a) A perturbed face carrying $B$. (b) In the expansion of \eqref{eq:defE} it is equivalent to a hole with three marked points. (c) The boundary of the hole is traversed clockwise, which gives the word $b_B=B^{ijk}\phi_k\phi_j\phi_i$. The surrounding annulus acts as the projection $\pi_Z$. (d) The result is a local insertion of the central element $z_B$.}
\label{fig:hole}
\end{figure}
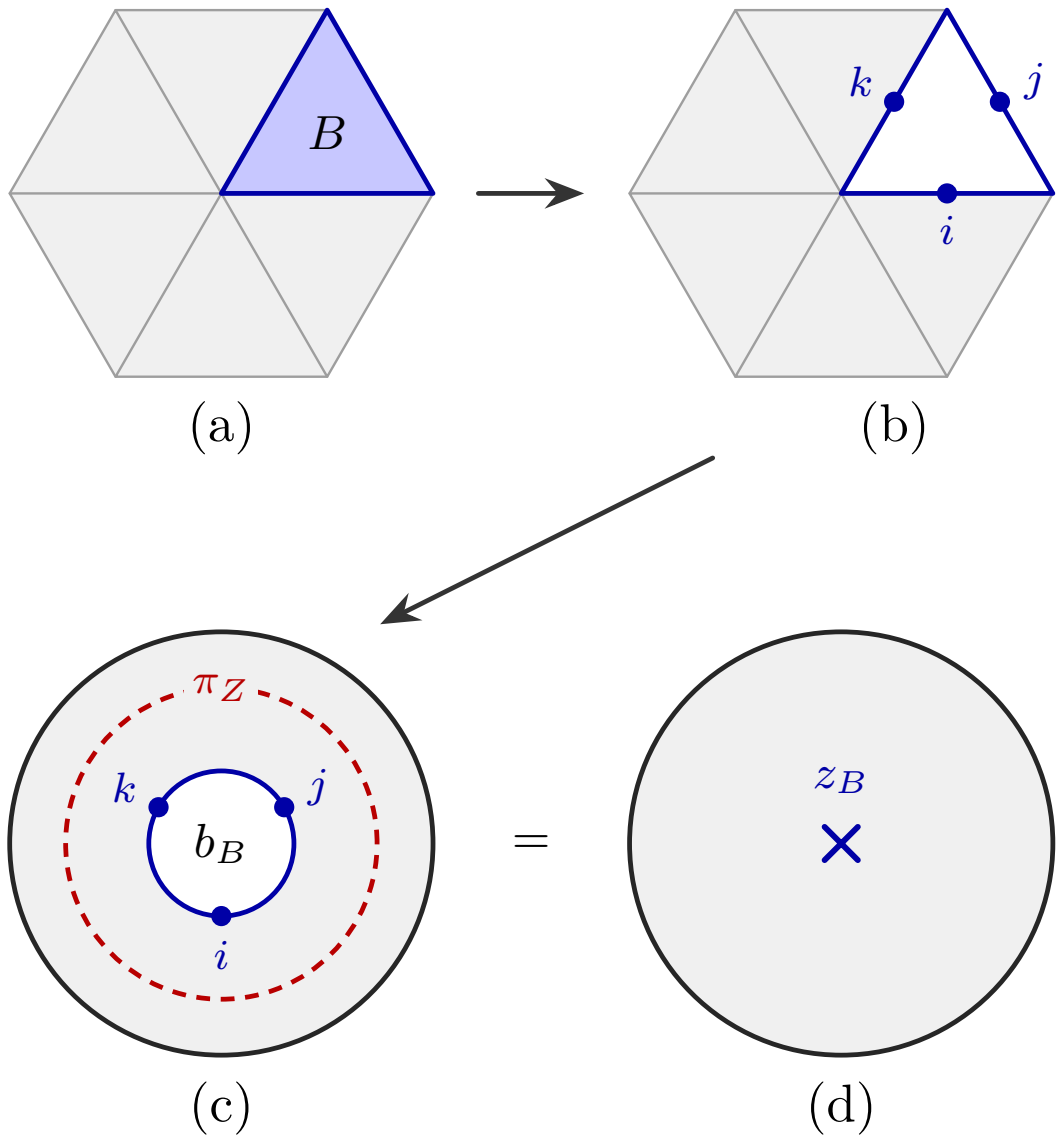

By \eqref{eq:conditions}, a disc with external legs $i_1,\ldots,i_m$ has the amplitude
\begin{equation}
\varepsilon(\phi_{i_1}\phi_{i_2}\cdots\phi_{i_m}).
\end{equation}
Cutting an annulus along one internal edge gives a disc in which two legs are contracted with $\kappa^{ij}$. If $x$ and $y$ are the ordered products of the boundary labels, one finds
\begin{equation}
\sum_i\varepsilon(x\phi^iy\phi_i)=\varepsilon(x\,\pi_Z(y)).
\label{eq:annulus}
\end{equation}
A face carrying $B$ is equivalent to a hole with three marked points contracted with $B^{ijk}$. Hence an isolated perturbed face inserts the central element
\begin{gather}
z_B=\pi_Z(b_B)=\sum_\alpha\beta_\alpha e_\alpha,\nonumber\\
b_B=B^{ijk}\phi_k\phi_j\phi_i,\qquad
\beta_\alpha=\frac{\tr(b_B)_\alpha}{n_\alpha}.
\label{eq:z}
\end{gather}
The reversed order of the factors comes from the orientation of the hole, see Figure~\ref{fig:hole}.

\begin{figure}[t]
\centering
\begin{tikzpicture}[fig]
  \begin{scope}
    \draw[outline,fill=figsurf] (0,0) circle (1.35);
    \draw[seam] (0.5,0) -- (1.35,0);
    \draw[outline,fill=white] (0,0) circle (0.5);
    \node at (0,1.62) {$x$};
    \node at (0,0) {$y$};
    \node[idx,figred] at (0.93,0.22) {$i$};
  \end{scope}
  \node at (1.95,0) {$=$};
  \begin{scope}[xshift=3.9cm]
    \draw[outline,fill=figsurf] (0,0) circle (1.35);
    \node at (0,1.62) {$x$};
    \pic at (0,-0.1) {ins=black!85};
    \node at (0,0.38) {$\pi_Z(y)$};
  \end{scope}
  \node[panel] at (1.95,-1.65) {(a)};
  \begin{scope}[xshift=1.95cm,yshift=-3.55cm]
    \draw[outline,fill=figsurf] (-3.25,0) .. controls (-3.25,0.85) and (-2.5,1.35) .. (-1.65,1.35)
      .. controls (-0.95,1.35) and (-0.65,0.95) .. (0,0.95) .. controls (0.65,0.95) and (0.95,1.35) .. (1.65,1.35)
      .. controls (2.5,1.35) and (3.25,0.85) .. (3.25,0) .. controls (3.25,-0.85) and (2.5,-1.35) .. (1.65,-1.35)
      .. controls (0.95,-1.35) and (0.65,-0.95) .. (0,-0.95) .. controls (-0.65,-0.95) and (-0.95,-1.35) .. (-1.65,-1.35)
      .. controls (-2.5,-1.35) and (-3.25,-0.85) .. cycle;
    \foreach \c in {-1.55,1.55}{
      \begin{scope}[xshift=\c cm]
        \fill[white] (-0.447,-0.022) .. controls (-0.2,0.21) and (0.2,0.21) .. (0.447,-0.022)
                      .. controls (0.2,-0.203) and (-0.2,-0.203) .. cycle;
        \draw[outline] (-0.447,-0.022) .. controls (-0.2,0.21) and (0.2,0.21) .. (0.447,-0.022);
        \draw[outline] (-0.6,0.12) .. controls (-0.3,-0.25) and (0.3,-0.25) .. (0.6,0.12);
      \end{scope}}
    \foreach \p in {(-2.6,0.3),(-0.1,0.3),(0.15,-0.4),(-1.45,-0.78),(1.7,0.78),(2.55,-0.35)}{\pic at \p {ins=figblue};}
    \node[figblue] at (0.32,0.36) {$z_B$};
    \node[panel] at (0,-1.75) {(b)};
  \end{scope}
\end{tikzpicture}
\caption{(a) Cutting an annulus along an internal edge (dashed) gives a disc with two contracted legs, and the inner boundary word $y$ is replaced by its projection to the center, see \eqref{eq:annulus}. (b) A closed surface with $r$ isolated perturbed faces. The insertions are central and can be moved freely, and each handle contributes $H$.}
\label{fig:annulus}
\end{figure}
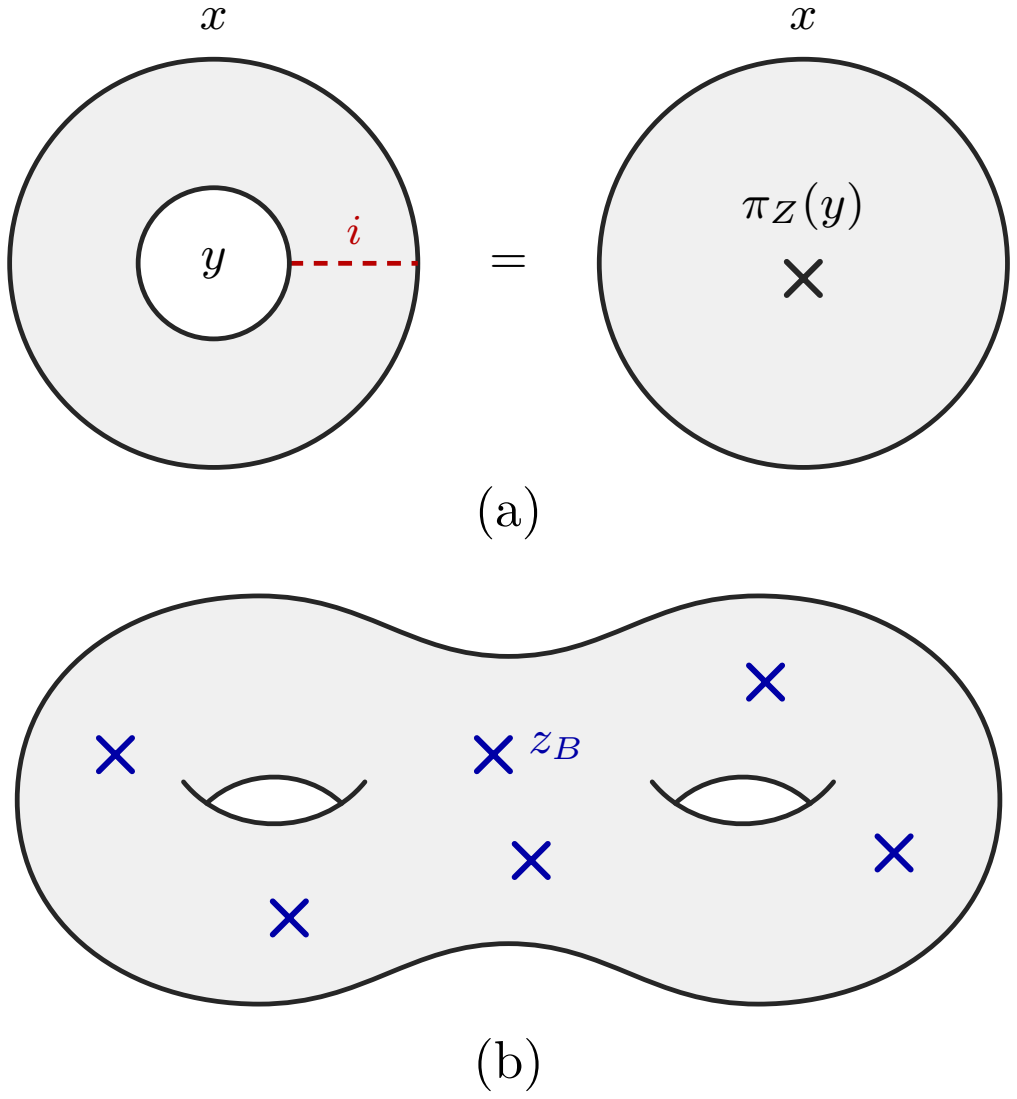

A handle contributes the central element
\begin{equation}
H=\sum_{i,j}\phi_i\phi_j\phi^i\phi^j=\sum_\alpha\frac{e_\alpha}{n_\alpha^2}.
\end{equation}
We take the lattice limit order by order in $B$. For $r$ marked faces the fraction of configurations sharing a vertex is $O(r^2\Delta_M/M)$, since the vertex degrees $d_v$ satisfy $\sum_v d_v^2\leq3M\Delta_M$. This is the separated-insertion argument of the dilute gas expansion \cite{Baez:1999bd}, with a degree bound that allows $\Delta_M$ to grow sublinearly. At fixed $r$ and $g$ the weights are uniformly bounded, because cutting out a neighborhood of the marked triangles leaves unperturbed surfaces of bounded topology, and triangulation independence reduces them to finitely many contractions. Thus only separated insertions survive, and the sum over their positions gives the factor $1/r!$. We obtain
\begin{gather}
\Tr E_g^{\Bh}=\sum_{r=0}^{\infty}\frac{\varepsilon(H^gz_B^r)}{r!}
=\sum_\alpha n_\alpha^{2-2g}e^{\beta_\alpha},
\label{eq:closedg}\\
(E^{\Bh})_{ijk}=\varepsilon(\phi_i\phi_j\phi_ke^{z_B})
=I_{ijl}(e^{L_{z_B}})^l{}_k,
\label{eq:closed}
\end{gather}
see Figure~\ref{fig:annulus}. The second expression is the disc with three external legs, i.e.\ the open exponent. For other boundaries one replaces $\phi_i\phi_j\phi_k$ by the ordered boundary product. In the limit $B$ enters only through one parameter $\beta_\alpha$ for each simple block.

\subsection{Differential equation}

Differentiating \eqref{eq:closed} gives
\begin{equation}
\frac d{dt}(E^{t\Bh})_{ijk}
=(E^{t\Bh})_{ijl}(L_{z_B})^l{}_k,\qquad E^0=I.
\label{eq:ODE}
\end{equation}
The derivative at $t=0$ is not $B_{ijk}$ but the projected tensor
\begin{equation}
B^c_{ijk}=\varepsilon(\phi_i\phi_j\phi_kz_B).
\end{equation}
In \cite{Akhmedov:2005pv} the differential equation was obtained by expanding the gluing relation of two discs
\begin{equation}
(E^{t\Bh})_{j_1j_2}{}^k(E^{s\Bh})_{j_3j_4k}
=(E^{(t+s)\Bh})_{j_1j_2j_3j_4}
\label{eq:gluing}
\end{equation}
at $s=0$. This relation follows from \eqref{eq:closed}, and its expansion gives
\begin{equation}
\frac d{dt}(E^{t\Bh})_{j_1j_2}{}^kI_{j_3j_4k}
=(E^{t\Bh})_{j_1j_2}{}^kB^c_{j_3j_4k}.
\label{eq:correctedODE}
\end{equation}
This is the equation obtained there, with $B$ replaced by $B^c$. The projection is necessary already for the diagonal two-dimensional algebra. As an example, take $B_{001}=B_{010}=B_{100}=1$ and all other components zero. Then $z_B=0$ and $E^{t\Bh}=I$, while the right-hand side with the original $B$ equals $1$ at $(j_1,j_2,j_3,j_4)=(0,0,0,1)$. In the same way, three discs glued around an interior vertex give one disc with the sum of the three parameters, since the vertex contributes $\sum_i\phi^i\phi_i=\one$. This is the composition law of the exponent.

\subsection{Edge and face perturbations}
\label{sec:gauge}

In \cite{Akhmedov:2005tn} another definition of the exponent was also proposed. In this case the faces carry the unperturbed $I$, and the edge contraction is replaced by
\begin{equation}
G^{ij}=\kappa^{ij}+\frac{C^{ij}}{M_1},
\end{equation}
where $M_1$ is the number of edges. An edge carrying $C^{ij}$ is a hole with two marked points and inserts the central element
\begin{equation}
\pi_Z(c_C),\qquad c_C=C^{ij}\phi_i\phi_j.
\end{equation}
The antisymmetric part of $C$ does not contribute, and we can take $C$ symmetric.

The two definitions are related by a change of variables which is exact at finite size. Write
\begin{gather}
G=Q\kappa^{-1}Q^T,\\
Q=(G\kappa)^{1/2}=\one+\frac{C\kappa}{2M_1}+O(M_1^{-2}),
\end{gather}
where the square root is taken near the identity. Each edge then carries one factor of $Q$ for each of its two neighboring faces. Moving these factors into the faces replaces $I$ by
\begin{equation}
I^Q_{ijk}=Q^l{}_iQ^m{}_jQ^n{}_kI_{lmn}
\end{equation}
and leaves the contraction $\kappa^{-1}$ on the edges. For a closed triangulation $2M_1=3M$, and we obtain
\begin{equation}
I^Q=I+\frac{B'}{M}+O(M^{-2}),
\end{equation}
where
\begin{multline}
B'_{ijk}=\tfrac13\bigl[(C\kappa)^l{}_iI_{ljk}\\
+(C\kappa)^l{}_jI_{ilk}+(C\kappa)^l{}_kI_{ijl}\bigr],
\label{eq:Bprime}
\end{multline}
in agreement with the matrix given in \cite{Akhmedov:2005pv}. By \eqref{eq:completeness} one has $\pi_Z(b_{B'})=\pi_Z(c_C)$, so that both definitions give the same exponent in the limit. Conversely, for a three-index $B$ the symmetric matrix $C^{ij}=\varepsilon(\phi^i\phi^jz_B)$ satisfies $c_C=z_B$.

\section{The hyperdeterminant identity}
\label{sec:main}

The linear term of the spherical amplitude \eqref{eq:closedg} defines the trace
\begin{equation}
\Tr_I\Bh:=B^{ijk}I_{kji}
=\varepsilon(z_B)=\tr_{\cA}L_{z_B},
\label{eq:trace}
\end{equation}
similarly to $\tr e^A=N+\tr A+\dots$ for an ordinary matrix. We normalize the hyperdeterminant of a $2\times2\times2$ tensor as the discriminant of a binary quadratic form,
\begin{gather}
\det(a_{\cdot\cdot k}\xi^k)=d_0\xi_0^2+d_1\xi_0\xi_1+d_2\xi_1^2,\nonumber\\
\Det(a)=d_1^2-4d_0d_2 .
\end{gather}
This coincides with Cayley's formula, and $\Det(\delta)=1$ for the diagonal tensor. Under $GL(2)^3$ it transforms as
\begin{multline}
\Det((P_1,P_2,P_3)\cdot a)\\
=(\det P_1\det P_2\det P_3)^2\Det(a).
\label{eq:covariance}
\end{multline}
By \eqref{eq:closed}, the exponent is obtained from $I$ by the action of $e^{L_{z_B}}$ on one index. Therefore
\begin{equation}
\Det E^{\Bh}=(\det e^{L_{z_B}})^2\Det I
=\Det(I)\,e^{2\Tr_I\Bh}.
\label{eq:main}
\end{equation}
The only two-dimensional semisimple complex algebra is $\C\oplus\C$. In the basis of idempotents $I=\delta$, and a change of basis $\phi_i=P_i{}^\alpha e_\alpha$ gives
\begin{gather}
I=(P,P,P)\cdot\delta,\qquad \kappa=PP^T,\nonumber\\
\Det I=(\det P)^6=(\det\kappa)^3,
\end{gather}
which gives the second relation in \eqref{eq:mainintro}. The logarithm of \eqref{eq:main} is defined by continuation from $B=0$. It is not single-valued, since the shift $z_B\mapsto z_B+2\pi i\,e_\alpha$ leaves the exponent unchanged.

The identity can be applied to the coupling to a two-form field. Let
\begin{equation}
\Bh=\frac12B_{\mu\nu}\,dX^\mu\wedge dX^\nu
\end{equation}
be a two-form with values in matrices with three indices. With a fixed semisimple algebra along the surface $\Sigma$, the regular area ordering of Akhmedov gives the exponent of $\int_\Sigma\Bh$, and
\begin{equation}
\frac{\Det E^{\int_\Sigma\Bh}}{\Det I}
=\exp\left(2\int_\Sigma\Tr_I\Bh\right).
\label{eq:twoform}
\end{equation}
Thus the normalized hyperdeterminant extracts the abelian part of the two-form coupling, in the same way as the determinant of a Wilson loop extracts the trace of a one-form connection.

The disc with two external legs is an ordinary matrix, and its determinant satisfies a similar identity for every value of $N$,
\begin{equation}
U_{ij}=\varepsilon(\phi_i\phi_je^{z_B}),
\qquad
\frac{\det U}{\det\kappa}=e^{\Tr_I\Bh}.
\label{eq:twoleg}
\end{equation}
\section{Hypermatrices of larger size}
\label{sec:larger}

\subsection{Determinantal form}

To an $N\times N\times N$ hypermatrix $a_{ijk}$ one can associate a form of degree $N$ in $N$ variables,
\begin{gather}
F_a(\xi)=\det(a_{\cdot\cdot k}\xi^k),\nonumber\\
F_{(P_1,P_2,P_3)\cdot a}(\xi)=\det P_1\det P_2\,F_a(P_3^T\xi).
\label{eq:Fa}
\end{gather}
For the exponent one has
\begin{equation}
E_{ijk}\xi^k=\varepsilon(\phi_i\phi_j\,y\,e^{z_B}),\qquad y=\xi^k\phi_k.
\end{equation}
Therefore
\begin{equation}
F_{E^{\Bh}}(\xi)=e^{\Tr_I\Bh}\,F_I(\xi),\qquad
F_I(\xi)=\det\kappa\;\mathcal N(y),
\label{eq:formid}
\end{equation}
where
\begin{equation}
\mathcal N(y)=\det L_y=\prod_\alpha(\det y_\alpha)^{n_\alpha}
\end{equation}
is the regular norm of $\cA$. The relation \eqref{eq:formid} holds for every $N$ and every semisimple algebra.

For $N\geq3$ the hyperdeterminant \cite{Gelfand:1994} vanishes if and only if the trilinear form has a singular point with all three arguments non-zero. For the exponent the trilinear form is $\varepsilon(y_1y_2y_3\,e^{z_B})$, and the singularity condition reads
\begin{equation}
y_2y_3=y_3y_1=y_1y_2=0.
\end{equation}
If $\cA$ is commutative, one can take three distinct primitive idempotents. If $\cA$ contains a matrix block of size at least two, one can take $y_1=y_2=y_3=E_{12}$ in that block. Thus $\Det E^{\Bh}=0$ for $N\geq3$.

\subsection{Hessian form of the identity}

For $N=2$ the discriminant of the quadratic form $F_a$ is minus its Hessian determinant. For $N\geq2$ we therefore consider the ratio
\begin{equation}
\mathcal D_a(\xi)=\frac{(-1)^{N-1}}{N-1}\,
\frac{\det\bigl(\partial_k\partial_lF_a(\xi)\bigr)}{F_a(\xi)^{N-2}}.
\label{eq:Dratio}
\end{equation}
By \eqref{eq:Fa} it satisfies
\begin{equation}
\mathcal D_{(P_1,P_2,P_3)\cdot a}(\xi)=(\det P_1\det P_2\det P_3)^2\,\mathcal D_a(P_3^T\xi),
\end{equation}
which has the form of the transformation law \eqref{eq:covariance} of Cayley's hyperdeterminant. For $N=2$ one has $\mathcal D_a=\Det a$. For $N\geq3$ and a generic hypermatrix it is a rational function of $\xi$.

For the structure tensor of a semisimple algebra the ratio \eqref{eq:Dratio} is a constant. Indeed, at a point where $y$ is invertible one has
\begin{equation}
\partial_k\partial_l\log F_I
=-\varepsilon\bigl(\phi_l\,y^{-1}\phi_k\,y^{-1}\bigr).
\end{equation}
The right-hand side is the form $-\kappa$ composed with the map $v\mapsto y^{-1}vy^{-1}$, whose determinant is $\mathcal N(y)^{-2}$. For a homogeneous function $F$ of degree $N$ in $N$ variables one has
\begin{equation}
\det(\partial_k\partial_lF)=(1-N)\,F^N\det(\partial_k\partial_l\log F).
\end{equation}
Together with \eqref{eq:formid} this gives
\begin{equation}
\mathcal D_{E^{\Bh}}(\xi)=(\det\kappa)^3\,e^{2\Tr_I\Bh}
\label{eq:hessid}
\end{equation}
for every $N\geq2$ and every semisimple algebra, commutative or not. It has the same form as \eqref{eq:mainintro}, with the same constant $\mathcal D_I=(\det\kappa)^3$ and the same exponent.

Since $F_{E^{\Bh}}$ and $F_I$ are proportional, the dependence on $B$ in \eqref{eq:hessid} follows by homogeneity once $\mathcal D_I$ is constant. The latter is an instance of a classical fact. The norm $\mathcal N$ is a relative invariant of the prehomogeneous vector space $\cA$ with the action of $\cA^\times\times\cA^\times$, and its Hessian is again a relative invariant \cite{Sato:1977}. A comparison of the characters shows that the Hessian is proportional to $\mathcal N^{N-2}$. Polynomials with this property were studied from a different point of view in \cite{Etingof:2002,Dolgachev:2000}. The new observations here are the transformation law of $\mathcal D_a$ and its value on the structure tensor.

\subsection{Inverse hypermatrix}

The identity $\det e^A=e^{\tr A}$ is the integrated form of $d\log\det A=\tr(A^{-1}dA)$. This relation also has an analog. We call a tensor $\tilde a^{ijk}$ an inverse of the hypermatrix $a_{ijk}$ if
\begin{equation}
\tilde a^{ijk}a_{ijl}=\delta^k_l,\quad
\tilde a^{ijk}a_{ilk}=\delta^j_l,\quad
\tilde a^{ijk}a_{ljk}=\delta^i_l.
\label{eq:inverse}
\end{equation}
For $N=2$ and $\Det a\neq0$ the inverse exists, is unique, and is given by
\begin{equation}
\tilde a^{ijk}=\frac12\,\frac{\partial\log\Det a}{\partial a_{ijk}}.
\end{equation}
For the structure tensor the completeness relations \eqref{eq:completeness} give
\begin{equation}
\tilde I^{ijk}=\varepsilon(\phi^j\phi^i\phi^k)=I^{jik}.
\end{equation}
Since $z_B$ is central, one finds for the exponent
\begin{equation}
\bigl(\widetilde{E^{\Bh}}\bigr)^{ijk}=\bigl(E^{-\Bh}\bigr)^{jik}.
\label{eq:inverseE}
\end{equation}
Thus, up to the order of the first two indices, the inverse of the surface exponent of $B$ is the surface exponent of $-B$, as for the ordinary exponent.\footnote{We are not aware of a discussion of the inverse \eqref{eq:inverse} for hypermatrices with three indices. For hypermatrices of even rank an inverse was defined through the derivative of the determinant in \cite{Tapia:2002du}.}

A variation along the $GL(N)^3$ orbit of the structure tensor has the form $\delta a=(X_1,X_2,X_3)\cdot a$ with matrices $X_1$, $X_2$, $X_3$ acting on the three indices, and \eqref{eq:inverse} gives
\begin{equation}
\tilde a^{ijk}\,\delta a_{ijk}=\tr X_1+\tr X_2+\tr X_3.
\end{equation}
Comparing with the transformation law of $\mathcal D_a$ we obtain
\begin{equation}
d\log\mathcal D_a=2\,\tilde a^{ijk}\,da_{ijk}
\label{eq:dlog}
\end{equation}
on this orbit, for every $N$. For $N\geq3$ the conditions \eqref{eq:inverse} do not fix $\tilde a$ uniquely, but they fix the right-hand side of \eqref{eq:dlog}. Integrating \eqref{eq:dlog} along $t\mapsto E^{t\Bh}$ one recovers \eqref{eq:hessid}.

\subsection{Cayley identity}

The classical Cayley identity states that for an $n\times n$ matrix $y$ of independent variables \cite{Howe:1991}
\begin{equation}
\det(\partial_y)\,(\det y)^{t}=t(t+1)\cdots(t+n-1)\,(\det y)^{t-1}.
\label{eq:cayleyclassical}
\end{equation}
Here $\det(\partial_y)$ is the differential operator obtained by replacing every matrix element by the corresponding derivative. The surface exponent satisfies an identity of the same type. In this identity the form $F_a$ plays the role of the determinant, and the differential operator is constructed from the inverse hypermatrix.

Since the inverse $\tilde a^{ijk}$ has upper indices, it defines a form in the dual variables $\eta_k$,
\begin{equation}
F_{\tilde a}(\eta)=\det(\tilde a^{\cdot\cdot k}\eta_k).
\end{equation}
Replacing $\eta_k$ by $\partial/\partial\xi^k$ we obtain a differential operator of order $N$ in the variables $\xi$.

The simplest example is the commutative algebra $\C^{\oplus N}$ in the basis of idempotents. In this case $I=\tilde I=\delta$ and $F_I=\xi^1\cdots\xi^N$, and one finds
\begin{equation}
\frac{\partial}{\partial\xi^1}\cdots\frac{\partial}{\partial\xi^N}\,
(\xi^1\cdots\xi^N)^{s+1}=(s+1)^N(\xi^1\cdots\xi^N)^{s}.
\end{equation}

For an arbitrary semisimple algebra the result is
\begin{gather}
F_{\tilde a}\Bigl(\frac{\partial}{\partial\xi}\Bigr)F_a(\xi)^{s+1}=b_{\cA}(s)\,F_a(\xi)^{s},\nonumber\\
b_{\cA}(s)=\prod_\alpha\prod_{i,k=0}^{n_\alpha-1}\Bigl(s+1+\frac{i-k}{n_\alpha}\Bigr).
\label{eq:capelli}
\end{gather}
It holds for the structure tensor, for the surface exponent, and for every hypermatrix $a=(P_1,P_2,P_3)\cdot I$ with the inverse $\tilde a=(P_1^{-T},P_2^{-T},P_3^{-T})\cdot\tilde I$. Indeed, $P_3$ only changes the variables $\xi$, and the factor $\det P_1\det P_2$ of $F_a$ cancels against the inverse factor of $F_{\tilde a}$. In particular, $b_{\cA}(s)$ does not depend on $B$.

It is therefore sufficient to consider $a=I$ for one block $\mathrm{Mat}_n$. In the basis of matrix units $F_I$ is proportional to $(\det y)^n$ and $F_{\tilde I}(\partial)$ to $\det(\partial_y)^n$, and the product of the two coefficients is $n^{-n^2}$. Applying \eqref{eq:cayleyclassical} $n$ times to $(\det y)^{n(s+1)}$ we obtain
\begin{multline}
n^{-n^2}\prod_{k=0}^{n-1}\prod_{i=0}^{n-1}\bigl(n(s+1)-k+i\bigr)\\
=\prod_{i,k=0}^{n-1}\Bigl(s+1+\frac{i-k}{n}\Bigr),
\end{multline}
which is the factor of the block in \eqref{eq:capelli}. For instance,
\begin{equation}
b_{\mathrm{Mat}_2}(s)=(s+1)^2\Bigl(s+\frac12\Bigr)\Bigl(s+\frac32\Bigr).
\end{equation}

The polynomial $b_{\cA}(s)$ is the $b$-function of the prehomogeneous vector space \cite{Sato:1977}. It is equal to $(s+1)^N$ if and only if $\cA$ is commutative. Thus, in contrast to the constant $\mathcal D_I$, it can distinguish algebras of the same dimension. Polynomial alternatives to the ratio \eqref{eq:Dratio} are discussed in Appendix~\ref{app:polynomial}.

\section{Tensile, nonrelativistic and null strings}
\label{sec:NG}

In this section we apply the previous results to strings. The first derivatives of the string embedding form a $2\times2\times2$ hypermatrix at every point of the worldsheet. We first recall this construction and explain the meaning of the different orbits. Then we show that for tensile strings the hypermatrix is a surface exponent, that the nonrelativistic string is obtained by expanding around such an exponent, and that null strings correspond to its contraction.

\subsection{Duff's hypermatrix}

Consider a string in flat space of signature $(2,2)$. The four coordinates $X^\mu$ can be written as a real $2\times2$ matrix
\begin{equation}
X^{AA'}=\frac{1}{\sqrt2}\begin{pmatrix}X^0+X^1&X^3+X^2\\ X^3-X^2&X^0-X^1\end{pmatrix},
\label{eq:Xmatrix}
\end{equation}
whose determinant gives the target space metric $\eta=\operatorname{diag}(-1,1,-1,1)$,
\begin{equation}
\det X^{AA'}=-\frac12\,\eta_{\mu\nu}X^\mu X^\nu .
\end{equation}
The embedding $X^{AA'}(\sigma,\tau)$ has eight first derivatives, and following Duff \cite{Duff:2006uz,Duff:2006ev} we collect them into the hypermatrix
\begin{equation}
a_{AA'm}=\partial_mX^{AA'},\qquad m=\sigma,\tau .
\label{eq:Duffa}
\end{equation}
The first two indices belong to the target space and the third one to the worldsheet. The target space rotations $SL(2,\R)\times SL(2,\R)$ act on $A$ and $A'$, and a change of the worldsheet coordinates acts on $m$ by its Jacobian.

To find the hyperdeterminant we contract the third index with a tangent vector $V^m$. The determinant of the resulting $2\times2$ matrix is proportional to the norm of the vector $V^m\partial_mX$,
\begin{equation}
q(V):=\det(V^m\partial_mX)=-\frac12h_{mn}V^mV^n,
\label{eq:qform}
\end{equation}
where $h_{mn}=\partial_mX\cdot\partial_nX$ is the induced metric. By definition $\Det a$ is the discriminant of this quadratic form, and therefore
\begin{equation}
\Det a=h_{\sigma\tau}^2-h_{\sigma\sigma}h_{\tau\tau}=-\det h.
\label{eq:Deth}
\end{equation}
Thus the Nambu-Goto action takes Duff's form
\begin{equation}
S_{\rm NG}=-T\int d^2\sigma\,\sqrt{-\det h}=-T\int d^2\sigma\,\sqrt{\Det a}.
\label{eq:NG}
\end{equation}
Its symmetries follow from the transformation law \eqref{eq:covariance}. The target space rotations have unit determinant and leave $\Det a$ invariant. Under a change of the worldsheet coordinates $\sqrt{\Det a}$ is multiplied by the absolute value of the Jacobian determinant, which compensates the change of the measure.

\subsection{Three types of worldsheets}

\begin{figure*}[t]
\centering
\begin{tikzpicture}[fig]
  \begin{scope}
    \fill[figsurf] (0,0) circle (1.4);
    \fill[blue!12] (0,0) -- (45:1.4) arc (45:135:1.4) -- cycle (0,0) -- (225:1.4) arc (225:315:1.4) -- cycle;
    \draw[figblue,line width=1.1pt] (225:1.4) -- (45:1.4) (135:1.4) -- (315:1.4);
    \draw[outline] (0,0) circle (1.4);
    \node[figblue] at (45:1.8) {$e_+$};
    \node[figblue] at (-45:1.8) {$e_-$};
    \node[align=center] at (0,-2.3) {$\Det a>0$, Lorentzian\\ $\R\oplus\R$, diagonal orbit\\ conformal maps};
  \end{scope}
  \draw[flow] (2.0,0) -- (3.1,0) node[midway,above=2pt] {$\zeta\to0$};
  \begin{scope}[xshift=5.1cm]
    \fill[figsurf] (0,0) circle (1.4);
    \draw[figred,line width=1.8pt] (0,-1.4) -- (0,1.4);
    \draw[outline] (0,0) circle (1.4);
    \draw[-{Stealth[length=3mm,width=2.6mm]},figred,line width=1.8pt] (0,0) -- (0,0.85);
    \node[figred] at (0.33,0.66) {$V$};
    \node[align=center] at (0,-2.3) {$\Det a=0$, null string\\ dual numbers, W orbit\\ $\mathfrak{bms}_3$};
  \end{scope}
  \draw[flow] (8.2,0) -- (7.1,0) node[midway,above=2pt] {$\zeta\to0$};
  \begin{scope}[xshift=10.2cm]
    \draw[outline,fill=figsurf] (0,0) circle (1.4);
    \draw[-{Stealth[length=2.6mm,width=2mm]},figgreen,line width=1.1pt] (0:0.7) arc (0:300:0.7);
    \node[figgreen] at (0,0) {$i$};
    \node[align=center] at (0,-2.3) {$\Det a<0$, Euclidean\\ $\C$, orbit of its structure tensor\\ holomorphic maps};
  \end{scope}
\end{tikzpicture}
\caption{The worldsheet tangent plane at a generic point. The lines are the real roots of $q$, i.e.\ the null directions of the induced metric. For a Lorentzian worldsheet they correspond to the idempotents $e_\pm$, and the shaded sectors contain the timelike directions. For a null string the two roots coincide in the direction $V$. For a Euclidean worldsheet there are no real roots, and the unit $i$ of $\C$ is the complex structure. In each case the residual symmetries act on the third index of the hypermatrix by multiplication by a unit of the algebra.}
\label{fig:EPH}
\end{figure*}
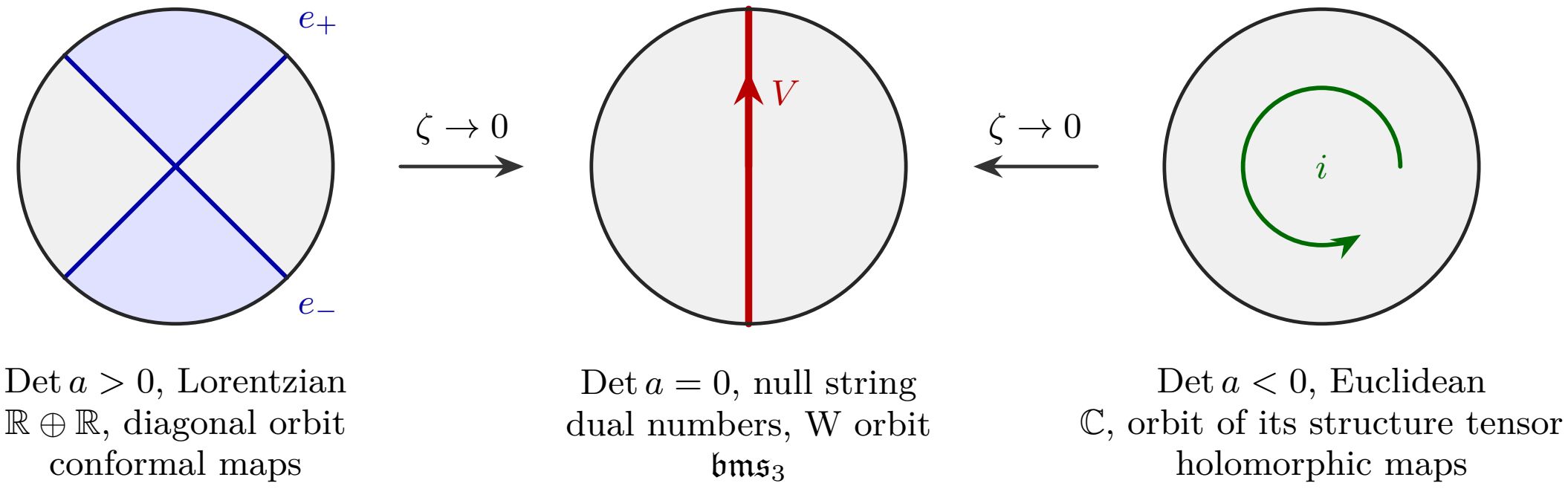

By invertible transformations of the three indices the hypermatrix can be brought to a simple form. The possible forms are the structure tensors of the algebras $\cA_\zeta=\R[x]/(x^2-\zeta)$. In the basis $\phi_0=1$, $\phi_1=x$ and with the Frobenius form $\hat\varepsilon(y_0+y_1x)=y_1$, which is non-degenerate for every real $\zeta$, the structure tensor $(I_\zeta)_{ijk}=\hat\varepsilon(\phi_i\phi_j\phi_k)$ has the non-zero components
\begin{equation}
(I_\zeta)_{001}=(I_\zeta)_{010}=(I_\zeta)_{100}=1,\quad (I_\zeta)_{111}=\zeta,
\label{eq:Is}
\end{equation}
and $\Det(I_\zeta)=4\zeta$. Real hypermatrices with $\Det\neq0$ form two $GL(2,\R)^3$ orbits, distinguished by the sign of $\Det$, and the generic hypermatrices with $\Det=0$ form one more orbit \cite{deSilva:2008,Stegeman:2010}. Hence at a generic point of the worldsheet one has
\begin{equation}
a=(P_1,P_2,P_3)\cdot I_\zeta,\qquad \operatorname{sign}\zeta=\operatorname{sign}\Det a,
\end{equation}
and there are three cases:
\begin{itemize}
\item $\Det a>0$, Lorentzian worldsheet. The algebra is $\R\oplus\R$ with the idempotents $e_\pm=\frac12(1\pm x/\sqrt\zeta)$.
\item $\Det a<0$, Euclidean worldsheet. The algebra is $\C$.
\item $\Det a=0$, null worldsheet. The algebra is that of the dual numbers $y_0+y_1x$ with $x^2=0$. It is not semisimple, and $I_0$ is the W tensor known from three-qubit entanglement.
\end{itemize}
The three cases can be distinguished by the form $q(V)$, whose real roots are the null directions of the worldsheet. There are two null directions in the first case, none in the second, and one double null direction in the third, see Figure~\ref{fig:EPH}. This is the classical trichotomy of hyperbolic, elliptic and parabolic planes \cite{Yaglom:1979}.

\subsection{Tensile strings}

For a Lorentzian worldsheet this simple form can be found explicitly. In the conformal gauge with null coordinates $\sigma^\pm$ one has $h_{++}=h_{--}=0$. By \eqref{eq:qform} this means that the matrices $\partial_+X$ and $\partial_-X$ have zero determinant, and each of them is a product of two spinors \cite{Hughston:1987iu}. On a patch with $h_{+-}<0$ one can write
\begin{equation}
\partial_\pm X^{AA'}=e^{\beta_\pm}\lambda_\pm^A\widetilde\lambda_\pm^{A'},
\label{eq:spinors}
\end{equation}
where the matrices $\Lambda=[\lambda_+\ \lambda_-]$ and $\widetilde\Lambda=[\widetilde\lambda_+\ \widetilde\lambda_-]$ have unit determinant. The spinors describe the directions of the two null vectors, and the functions $\beta_\pm$ describe their scales.

Equation \eqref{eq:spinors} means that the target space rotation by $\Lambda^{-1}$ and $\widetilde\Lambda^{-1}$ brings $a$ to a diagonal form with the two non-zero components
\begin{equation}
E_{+++}=e^{\beta_+},\qquad E_{---}=e^{\beta_-}.
\end{equation}
This is the surface exponent $E^{\Bh}$ of the algebra $\R\oplus\R$ in the basis of idempotents, where $I=\delta$ and $z_B=\beta_+e_++\beta_-e_-$. Therefore
\begin{equation}
a=(\Lambda,\widetilde\Lambda,\one)\cdot E^{\Bh},\qquad
\sqrt{\Det a}=e^{\Tr_I\Bh}=e^{\beta_++\beta_-},
\label{eq:tensile}
\end{equation}
where the frames $\Lambda$, $\widetilde\Lambda$ and the background $\Bh$ depend on the point of the worldsheet. Thus the hypermatrix of a tensile string is a surface exponent in a moving frame, and the identity \eqref{eq:main} gives the Nambu-Goto density.

A conformal transformation $\sigma^\pm\mapsto f_\pm(\sigma^\pm)$ with $f_\pm'>0$ shifts $\beta_\pm$ by $-\log f_\pm'$. Equivalently, the third index of the exponent is multiplied by a unit of the algebra,
\begin{equation}
E^{\Bh}\mapsto E^{\Bh}\times_3e^{-L_z},\qquad e^z=f'_+e_++f'_-e_- .
\label{eq:confunit}
\end{equation}
Here $(a\times_3M)_{ijk}=a_{ijl}M^l{}_k$ denotes the action of a matrix on the third index. Then $\sqrt{\Det a}$ is divided by $f'_+f'_-$, as required for the invariance of the action.

\subsection{Nonrelativistic strings}

The nonrelativistic string \cite{Gomis:2000bd,Danielsson:2000gi}, see \cite{Oling:2022fft} for a review, is obtained by scaling two directions of the target space, called longitudinal, with a large parameter $\omega$. We take $X^{00}$ and $X^{11}$ as the longitudinal directions and $X^{01}$ and $X^{10}$ as the transverse ones.\footnote{In signature $(2,2)$ the transverse plane is then Lorentzian. The expansion \eqref{eq:NRexp} does not depend on the transverse signature.} After the rescaling the hypermatrix is a sum of two parts,
\begin{equation}
a=\omega\,a_L+a_T,
\end{equation}
where $a_L$ contains the components $\partial_mX^{00}$ and $\partial_mX^{11}$, and $a_T$ contains $\partial_mX^{01}$ and $\partial_mX^{10}$. The two parts do not mix in the quadratic form \eqref{eq:qform}, and the induced metric is $h_{mn}=\omega^2h^L_{mn}+h^T_{mn}$. Therefore the expansion of the hyperdeterminant contains only three terms,
\begin{multline}
\Det a=\omega^4\,\Det a_L\\
+\omega^2\,\Det a_L\,(h^L)^{mn}h^T_{mn}+\Det a_T .
\label{eq:Detexp}
\end{multline}
Taking the square root we obtain
\begin{multline}
\sqrt{\Det a}=\omega^2\sqrt{\Det a_L}\\
+\tfrac12\sqrt{\Det a_L}\,(h^L)^{mn}h^T_{mn}+O(\omega^{-2}).
\label{eq:NRexp}
\end{multline}

The first two terms have a simple meaning. The longitudinal hypermatrix $a_L$ is already diagonal in the target space indices. In the conformal gauge of the longitudinal metric one can choose $\partial_-X^{00}=\partial_+X^{11}=0$, and $a_L$ has the form \eqref{eq:tensile} with trivial frames,
\begin{equation}
a_L=E^{\Bh},\qquad e^{\beta_+}=\partial_+X^{00},\quad e^{\beta_-}=\partial_-X^{11},
\end{equation}
on a patch where both derivatives are positive. Hence the divergent term is $\omega^2e^{\Tr_I\Bh}$. It is the pullback of the two-form $dX^{00}\wedge dX^{11}$ up to a sign, and it is canceled by the coupling to a critical $B$-field \cite{Andringa:2012uz,Bergshoeff:2018yvt}. The finite term gives the Nambu-Goto Lagrangian of the nonrelativistic string,
\begin{equation}
\mathcal L_{\rm NR}=-\frac T2\sqrt{-\det h^L}\,(h^L)^{mn}\,\partial_mX_T\cdot\partial_nX_T ,
\end{equation}
where $X_T$ denotes the transverse coordinates. Thus the nonrelativistic Lagrangian is the first correction to the surface exponent $a_L$, which comes from the transverse components of the hypermatrix.

\subsection{Exponent of the dual numbers}

For null strings $\Det a=0$, and the corresponding algebra $\cA_0$ is not semisimple. The lattice construction of Section~\ref{sec:tqft} does not apply directly in this case, and we define the exponent by the limit $\zeta\to0$. For $\zeta\neq0$ consider
\begin{equation}
E_\zeta(z)_{ijk}=\hat\varepsilon\bigl(\phi_i\phi_j\phi_k\,e^{z}\bigr),\qquad z=z_0+z_1x .
\label{eq:Ezeta}
\end{equation}
It differs from Akhmedov's exponent only by the choice of the Frobenius form. The latter is defined with the regular trace $\varepsilon_\zeta(y_0+y_1x)=2y_0$, and the relation $\hat\varepsilon(y)=\varepsilon_\zeta(\rho\,y)$ with $\rho=x/(2\zeta)$ means that $\rho$ is inserted on one external leg. The insertion is singular at $\zeta=0$, but \eqref{eq:Ezeta} has a finite limit if $B$ is scaled with $\zeta$ such that $z$ is fixed,
\begin{gather}
E_0(z)=I_0\times_3e^{L_z},\nonumber\\
e^{L_z}=e^{z_0}\begin{pmatrix}1&0\\ z_1&1\end{pmatrix}.
\label{eq:E0}
\end{gather}
The component $z_0$ rescales the hypermatrix, and the nilpotent component $z_1$ acts by a shear.

This exponent satisfies the gluing relation \eqref{eq:gluing} and the differential equation \eqref{eq:ODE}. The composition law, however, glues three discs around an interior vertex, and for $E_0$ it produces the additional factor $\sum_i\phi^i\phi_i=2x$. This element, called the window element of the algebra, is not invertible, which is the obstruction to triangulation independence \cite{Lauda:2006mn}. Since $\Det I_0=0$, both sides of the identity \eqref{eq:main} vanish. The identity for two external legs survives,
\begin{equation}
U_{ij}=\hat\varepsilon(\phi_i\phi_je^{z}),\qquad
\frac{\det U}{\det\hat\kappa}=e^{\tr L_z}=e^{2z_0},
\label{eq:twolegdual}
\end{equation}
where $\hat\kappa_{ij}=\hat\varepsilon(\phi_i\phi_j)$. Thus for the dual numbers the scale of the exponent is given by $e^{\tr L_z}$ instead of the hyperdeterminant.

\subsection{Null strings}

The Nambu-Goto action \eqref{eq:NG} cannot be used for a null string, since $\Det a=0$. The tensionless string is described instead by the action \cite{Isberg:1993av}
\begin{equation}
S=\int d^2\sigma\,V^mV^n\,\partial_mX\cdot\partial_nX
=-2\int d^2\sigma\;q(V),
\label{eq:ILST}
\end{equation}
where $V^m$ is a vector density on the worldsheet. In terms of the hypermatrix, the tensile Lagrangian is the square root of the discriminant of $q$, while the tensionless Lagrangian is the value of $q$ at $V$. The equation of motion of $V^m$ is $h_{mn}V^n=0$. It means that $V$ is a double root of $q$, and hence $\Det a=0$ on every solution. According to the classification above, at a generic point $a$ is then equivalent to the structure tensor $I_0$ of the dual numbers. In the following we find this form explicitly for the solutions, show how the symmetries of the null string act on it, and obtain it as a limit of tensile strings.

\emph{Hypermatrix of a solution.} In the gauge $V^\sigma=0$, $V^\tau=\mathrm{const}$ the equations of motion are solved by
\begin{gather}
X=X_0(\sigma)+\tau p(\sigma),\nonumber\\
p\cdot p=0,\qquad p\cdot X_0'=0.
\label{eq:nullsol}
\end{gather}
Every point of the string moves along a null line in the direction $p$, which is orthogonal to the string. The two constraints are solved by spinors,
\begin{equation}
p=\lambda\widetilde\lambda^T,\qquad X_0'=\lambda\widetilde\mu^T+\nu\widetilde\lambda^T .
\end{equation}
Then the two slices of the hypermatrix are
\begin{gather}
\partial_\tau X=\Gamma\begin{pmatrix}1&0\\0&0\end{pmatrix}\widetilde\Gamma^T,\quad
\partial_\sigma X=\Gamma\begin{pmatrix}0&1\\1&0\end{pmatrix}\widetilde\Gamma^T,\nonumber\\
\Gamma=[\lambda\ \ \nu+\tau\lambda'],\qquad
\widetilde\Gamma=[\widetilde\lambda\ \ \widetilde\mu+\tau\widetilde\lambda'].
\label{eq:nullslices}
\end{gather}
The two constant matrices are the slices of $I_0$, where $\sigma$ corresponds to the unit $1$ and $\tau$ to the nilpotent element $x$. Therefore, at points where $\Gamma$ and $\widetilde\Gamma$ are invertible,
\begin{equation}
a=(\Gamma,\widetilde\Gamma,\one)\cdot I_0 .
\label{eq:nullW}
\end{equation}
On a patch with $\det\Gamma>0$ and $\det\widetilde\Gamma>0$ we can normalize the frames to unit determinant and move the scale to the exponent,
\begin{gather}
a=(\Lambda,\widetilde\Lambda,\one)\cdot E_0(z),\nonumber\\
e^{2z_0}=\det\Gamma\,\det\widetilde\Gamma,\qquad z_1=0.
\label{eq:nullexp}
\end{gather}
This is the analog of \eqref{eq:tensile}, i.e.\ the hypermatrix of a null string is an exponent of the dual numbers in a moving frame. The Nambu-Goto density $\sqrt{\Det a}$ vanishes, but the length along the string does not. It is determined by the only non-zero component of the induced metric,
\begin{equation}
h_{\sigma\sigma}=2\det\Gamma\,\det\widetilde\Gamma=2e^{\tr L_z},
\label{eq:nulldensity}
\end{equation}
and $e^{\tr L_z}$ plays the same role here as $e^{\Tr_I\Bh}$ for tensile strings.

\emph{Symmetries.} The gauge is preserved by the transformations
\begin{equation}
\sigma\mapsto f(\sigma),\qquad \tau\mapsto f'(\sigma)\tau+\chi(\sigma),
\end{equation}
which generate the algebra $\mathfrak{bms}_3$, isomorphic to the two-dimensional Galilean conformal algebra \cite{Bagchi:2013bga}. For $f'>0$ their Jacobian is multiplication by a unit $e^{w}$ of the dual numbers,
\begin{equation}
\begin{pmatrix} f' & 0\\ f''\tau+\chi' & f'\end{pmatrix}
=e^{L_w},\quad
w=\log f'+x\,\frac{f''\tau+\chi'}{f'},
\label{eq:nulljac}
\end{equation}
where we used $e^{w_0+w_1x}=e^{w_0}(1+w_1x)$. It acts on the third index, and the exponent transforms as
\begin{equation}
E_0(z)\mapsto E_0(z)\times_3e^{-L_w}=E_0(z-w).
\label{eq:nullbms}
\end{equation}
This is the same rule as \eqref{eq:confunit} for the conformal transformations, with $\R\oplus\R$ replaced by the dual numbers. The component $w_0=\log f'$ rescales $h_{\sigma\sigma}$ by $f'^{-2}$. The supertranslations $\chi(\sigma)$ change only the nilpotent component of $z$, on which $h_{\sigma\sigma}$ does not depend.

\emph{Limit of tensile strings.} The degeneration $I_\zeta\to I_0$ can also be realized by solutions of the tensile string. Let us consider the embeddings
\begin{equation}
 X_\zeta(\sigma,\tau)=\begin{pmatrix}\tau&\sigma\\ \sigma&\zeta\tau\end{pmatrix},\qquad \zeta>0 .
\end{equation}
Their hypermatrix is exactly $I_\zeta$ in \eqref{eq:Is}. The induced metric is constant, and the Nambu-Goto equations are satisfied. We scale the tension as $T=T_0\sqrt\zeta$ with $T_0>0$. The momentum density
\begin{equation}
 \Pi_\mu=-T\sqrt{-\det h}\,h^{\tau n}\partial_nX_\mu=T_0\,\partial_\tau X_\mu
\end{equation}
then stays finite as $\zeta\to0$, while $\Pi^2=-2T_0^2\zeta$ vanishes. Thus in the limit one obtains a null string with the hypermatrix $I_0$. Related worldsheet contractions were considered by Bagchi \cite{Bagchi:2013bga} and by Gomis and Yan \cite{Gomis:2023eav}, and related orbit degenerations appear in the black hole/qubit correspondence \cite{Borsten:2008wd}.

Tensile and null strings are compared in Table~\ref{tab:strings}.

\begin{table}[b]
\caption{Hypermatrix description of tensile and null strings. In both cases the frames $\Lambda$ and $\widetilde\Lambda$ act on the target space indices, and the symmetries act on the worldsheet index by units of the algebra.}
\label{tab:strings}
\begin{ruledtabular}
\begin{tabular}{lcc}
 & Tensile & Null\\
\hline
Algebra & $\R\oplus\R$ & dual numbers\\
Hyperdeterminant & $\Det a>0$ & $\Det a=0$\\
Hypermatrix & $(\Lambda,\widetilde\Lambda,\one)\cdot E^{\Bh}$ & $(\Lambda,\widetilde\Lambda,\one)\cdot E_0(z)$\\
Scale & $\sqrt{\Det a}=e^{\Tr_I\Bh}$ & $h_{\sigma\sigma}=2e^{\tr L_z}$\\
Symmetry & conformal & $\mathfrak{bms}_3$\\
\end{tabular}
\end{ruledtabular}
\end{table}

\section{Concluding remarks}

We obtained the central element which an arbitrary cyclic face perturbation induces in Akhmedov's surface exponent. It fixes the source in the differential equation \eqref{eq:correctedODE} and relates the edge and face prescriptions. We derived the analog \eqref{eq:main} of $\det e^A=e^{\tr A}$ for Cayley's hyperdeterminant and its extension \eqref{eq:hessid} to every $N$ and every semisimple algebra. We applied these results to the hypermatrix formed by the derivatives of the string embedding. For tensile strings it is a surface exponent of $\R\oplus\R$ in a moving frame, and the Nambu-Goto Lagrangian of the nonrelativistic string is the first correction to the longitudinal exponent. For null strings the hyperdeterminant vanishes. In this case the hypermatrix is an exponent of the dual numbers, and the $\mathfrak{bms}_3$ transformations act on it by the units of this algebra. There are several potential directions to extend our work.

For semisimple algebras all insertions are projected to the center, and the contributions of the poles of the diamond-type graphs commute as well. Therefore a non-abelian surface holonomy requires a different construction. The contraction to the dual numbers does not provide it, since this algebra is commutative. It would be interesting to find a lattice definition of the exponent \eqref{eq:E0}, for instance with a modified vertex weight which takes into account the window element $2x$, and to study its relation to the representations of $\mathfrak{bms}_3$ in tensionless string theory. It would also be interesting to understand how the construction is related to the approaches of \cite{Girelli:2003ev,Baez:2005qu,Schreiber:2008kcv,Gustavsson:2026qfs,Suprun:2024lkc}.

The nonrelativistic string is one member of a family of decoupling limits of string theory \cite{Gomis:2023eav}. It would be interesting to understand whether the other limits of this family also admit a description as expansions of the hyperdeterminant around a degenerate hypermatrix.

The hypermatrices for which the ratio \eqref{eq:Dratio} is constant form a special class which contains the surface exponents. It would be interesting to describe this class, and to find explicit polynomial invariants which do not vanish on the structure tensors of all semisimple algebras.

\begin{acknowledgments}
I would like to thank Emil Akhmedov, who began teaching us when we were first-year undergraduates and he was working on the subject of this paper. I learned much of it from the seminars in which he presented this work. Over the past twenty years we have returned to these questions from time to time, in particular to the Yang-Baxter equation, which also appears in this area. I am grateful to him for these stimulating discussions. I also thank my students Ege \c{C}oban, Melisa Do\u{g}an, Mustafa Mullahasano\u{g}lu, Yaren Y\i{}ld\i{}r\i{}m and An\i{}l Kahraman for fruitful discussions on this topic.

Parts of the computations, of the code and of the drafting of this paper were carried out with the assistance of the AI systems Claude (Anthropic) and ChatGPT (OpenAI). I thank Anthropic and OpenAI for access to their models through the Claude Team plan for scientists and the ChatGPT for Academic Researchers program. This work is supported by the Istanbul Integrability and Stringy Topics Initiative (\href{https://istringy.org}{istringy.org}).
\end{acknowledgments}

\appendix

\section{Diamond-type graphs}
\label{sec:diamond}

\subsection{Resummation of the polar contributions}

In the main text we assumed that the vertex degrees grow slower than $M$. Akhmedov also considered graphs which violate this condition \cite{Akhmedov:2005tn}. A diamond-type graph has two poles, and between them there are $K$ layers of quadrilaterals. Let $L$ be the number of edges around each ring. The two polar fans have $L$ faces each, and the layers have $2KL$ triangles in total. A face belongs to a given fan with probability
\begin{equation}
\theta=\frac{1}{2(K+1)}
\end{equation}
and to the bulk with probability $1-2\theta$. Handles are included by replacing a fixed patch away from the poles, which changes these numbers by $O(1)$.

\begin{figure}[t]
\centering
\begin{tikzpicture}[fig,scale=0.8]
  \begin{scope}
    \fill[figsurf] (0:2.2) \foreach \a in {30,60,...,330}{ -- (\a:2.2)} -- cycle;
    \foreach \a in {0,30,...,330}{
      \draw[mesh] (0,0) -- (\a:1.25) -- (\a+30:1.25);
      \draw[mesh] (\a:1.25) -- (\a:2.2) -- (\a+30:2.2) -- cycle;}
    \foreach \a in {30,120,240}{
      \draw[draw=figblue,fill=blue!22,line width=0.8pt] (0,0) -- (\a:1.25) -- (\a+30:1.25) -- cycle;}
    \foreach \a in {60,180,300}{
      \draw[draw=figgreen,fill=green!25,line width=0.8pt] (\a:1.25) -- (\a:2.2) -- (\a+30:2.2) -- cycle;}
    \fill (0,0) circle (2.4pt);
    \node[panel] at (0,-2.7) {(a)};
  \end{scope}
  \draw[flow] (2.4,0) -- (3.2,0);
  \begin{scope}[xshift=5.6cm]
    \draw[outline,fill=figsurf] (0,0) circle (2.2);
    \draw[seam] (0,0) circle (1.02);
    \draw[draw=figblue,fill=white,line width=0.9pt] (0,0) circle (0.62);
    \foreach \a in {10,50,...,330}{\fill[figblue] (\a:0.62) circle (1.6pt);}
    \node[figblue] at (0,0) {$b_B^{\,p}$};
    \node[figred] at (0,-1.34) {$\pi_Z(b_B^{\,p})$};
    \foreach \a/\r in {65/1.6,185/1.6,320/1.7}{
      \pic at (\a:\r) {ins=figgreen};
      \path (\a:\r) ++(0,0.34) node[figgreen] {$z_B$};}
    \node[panel] at (0,-2.7) {(b)};
  \end{scope}
\end{tikzpicture}
\caption{Diamond-type graphs. (a) Perturbed faces in the polar fan (blue) always touch, while perturbed faces in the bulk (green) are typically isolated. (b) The $p$ polar faces form a single hole with the boundary word $b_B^{\,p}$, and its annulus gives $\pi_Z(b_B^{\,p})$. Each bulk face gives $z_B$.}
\label{fig:diamond}
\end{figure}
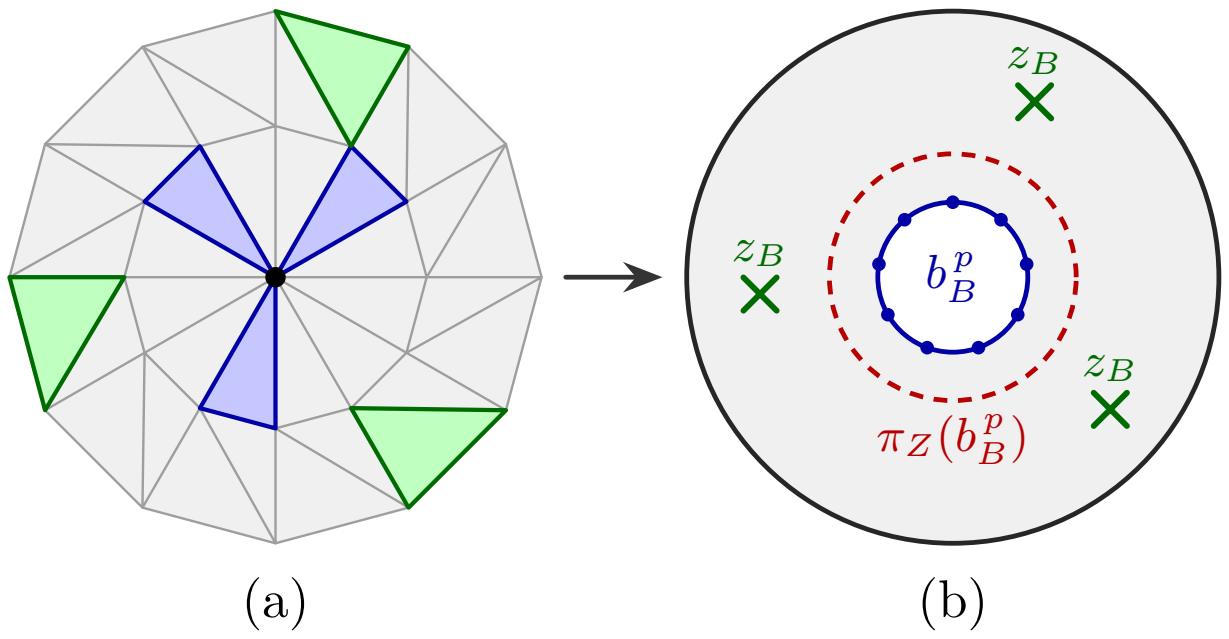

Consider $p$ and $q$ perturbed faces in the two fans and $r$ in the bulk, and set $m=p+q+r$. Configurations in which the faces share a vertex other than the pole of their fan are suppressed by $1/M$. The normalized number of the remaining ones is
\begin{equation}
 M^{-m}\binom{L}{p}\binom{L}{q}\binom{2KL}{r}
 \longrightarrow \frac{\theta^{p+q}(1-2\theta)^r}{p!\,q!\,r!}.
\end{equation}
In the bulk each perturbed face inserts $z_B$ as before. The perturbed faces of one fan, on the other hand, always meet at the pole. Together they form a single hole, whose boundary traverses the three sides of each marked triangle in turn. The unmarked sectors contract by completeness and join successive triples without an intervening annulus. The boundary word is therefore $b_B^{\,p}$, and only the outer annulus projects it to the center (Figure~\ref{fig:diamond}). Thus the hole inserts $\pi_Z(b_B^p)$ instead of $\pi_Z(b_B)^p$. Summing over $p$, $q$ and $r$ we obtain
\begin{gather}
\Tr E_{g,K}^{\Bh}=\varepsilon(H^gu_K),\nonumber\\
u_K=\pi_Z\bigl(e^{\theta b_B}\bigr)^2e^{(1-2\theta)z_B}.
\label{eq:diamond}
\end{gather}
The expansion to second order,
\begin{multline}
u_K=\one+z_B+\tfrac12\bigl[(1-2\theta^2)z_B^2\\
+2\theta^2\pi_Z(b_B^2)\bigr]+O(B^3),
\end{multline}
reproduces the coefficients of separate and merged holes found by Akhmedov. In the limit $K\to\infty$ one recovers $e^{z_B}$. For a commutative algebra $\pi_Z$ is the identity map, and $u_K=e^{z_B}$ for any $K$.

For a non-commutative algebra the poles make a difference. For instance, take $\cA=\mathrm{Mat}_2$ and choose $B$ such that
\begin{equation}
b_B=\begin{pmatrix}\lambda&0\\0&-\lambda\end{pmatrix}.
\end{equation}
Then $z_B=0$, and the regular exponent does not see this perturbation. On the diamond-type graphs
\begin{equation}
u_K=\cosh^2(\theta\lambda)\,\one,\quad
\Tr E_{g,K}^{\Bh}=2^{2-2g}\cosh^2(\theta\lambda).
\label{eq:Mat2example}
\end{equation}

\subsection{Composition law}
\label{sec:invisible}

Let us now find when the diamond-type graphs give the regular amplitudes. Fix a finite $K$ and replace $B$ by $tB$. We compare the disc amplitudes for all boundary labels as functions of $t$ near zero. By non-degeneracy of $\kappa$ this is equivalent to comparing the central elements $u_K(t)$ and $e^{tz_B}$. Write
\begin{gather}
(b_B)_\alpha=\beta_\alpha\one_\alpha+N_\alpha,\qquad \tr N_\alpha=0,\nonumber\\
m_\alpha(s)=\frac{1}{n_\alpha}\tr\bigl(e^{sN_\alpha}\bigr).
\end{gather}
Then \eqref{eq:diamond} gives
\begin{equation}
 (u_K(t))_\alpha=e^{t\beta_\alpha}m_\alpha(\theta t)^2\one_\alpha .
 \label{eq:polarMoment}
\end{equation}

The following three conditions are equivalent:
\begin{gather}
u_K(t)=e^{tz_B}\quad\text{near }t=0,
\label{eq:cond1}\\
u_K(t+s)=u_K(t)\,u_K(s)\quad\text{for small }s,\,t,
\label{eq:cond2}\\
N_\alpha\ \text{is nilpotent for every }\alpha.
\label{eq:cond3}
\end{gather}
If they hold for one finite $K$, they hold for all finite $K$ and all complex $t$.

Indeed, \eqref{eq:cond1} implies \eqref{eq:cond2}. Conversely, since $m_\alpha(0)=1$ and $m_\alpha'(0)=0$, one has $u_K(0)=\one$ and $u_K'(0)=z_B$. Differentiating the composition law at $s=0$ yields
\begin{equation}
u_K'(t)=u_K(t)\,z_B
\end{equation}
and hence \eqref{eq:cond1}. Under this condition \eqref{eq:polarMoment} gives $m_\alpha(s)^2=1$, and therefore $m_\alpha(s)=1$ near zero. Its derivatives give $\tr N_\alpha^j=0$ for $j\geq1$, and by Newton's identities $N_\alpha$ is nilpotent. In the opposite direction, every positive power of a nilpotent matrix has zero trace, so that $m_\alpha(s)=1$ identically.

For example, the element $b_B=\beta\one+E_{12}\in\mathrm{Mat}_2$ is non-central and gives exactly the regular amplitude, in contrast to \eqref{eq:Mat2example}. More generally, the dependence of the amplitude on $t$ determines $\beta_\alpha$ and $m_\alpha$, and therefore the spectrum of $(b_B)_\alpha$ with multiplicities. The sizes of the Jordan blocks remain undetermined. Since all polar factors lie in the center, the diamond-type graphs do not produce a non-abelian surface holonomy.

\subsection{Determinant of the two-leg amplitude}

On the diamond-type graphs $u_K$ replaces $e^{z_B}$ also in \eqref{eq:twoleg}. With the normalized trace $\langle X\rangle_\alpha=\tr X_\alpha/n_\alpha$ in each block we find
\begin{multline}
\log\frac{\det U_K}{\det\kappa}
=\Tr_I\Bh\\
+2\sum_\alpha n_\alpha^2
\left[\log\langle e^{\theta b_B}\rangle_\alpha-\theta\langle b_B\rangle_\alpha\right].
\label{eq:cumulants}
\end{multline}
This relation holds as a formal series in $B$, or by continuation from $B=0$ as long as the averages $\langle e^{\theta b_B}\rangle_\alpha$ do not vanish. The second term has the form of a generating function of connected correlators, where $\theta$ plays the role of a coupling. Its leading term is $\theta^2\sum_\alpha n_\alpha^2(\langle b_B^2\rangle_\alpha-\langle b_B\rangle_\alpha^2)$. Therefore the poles detect the fluctuations of $b_B$ around its central value.

\vspace{8pt}
\section{Polynomial invariants}
\label{app:polynomial}

Polynomial $SL(N)^3$-invariants of a hypermatrix can be obtained from invariants of the form $F_a$. Since $F_{E^{\Bh}}$ and $F_I$ are proportional, any homogeneous invariant $\mathcal J$ of degree $m$ satisfies
\begin{equation}
\mathcal J(F_{E^{\Bh}})=e^{m\Tr_I\Bh}\,\mathcal J(F_I)
\end{equation}
The non-trivial question is whether there is an invariant with $\mathcal J(F_I)\neq0$.

For $N=3$ the only semisimple algebra is $\C\oplus\C\oplus\C$, and in the basis of idempotents $F_I=\xi_1\xi_2\xi_3$. The Aronhold invariant of degree four \cite{Sturmfels:1993} does not vanish on this cubic. For even $N$ there is an invariant of degree $N$,
\begin{equation}
C_N(F)=\epsilon^{k^1_1\ldots k^N_1}\cdots\epsilon^{k^1_N\ldots k^N_N}
F_{k^1_1\ldots k^1_N}\cdots F_{k^N_1\ldots k^N_N},
\label{eq:CN}
\end{equation}
where $F_{k_1\ldots k_N}$ is the symmetric tensor of coefficients. For $N=2$ one has $C_2(F_a)=-\frac12\Det a$. For $N=4$ there are two semisimple algebras, $\C^{\oplus4}$ and $\mathrm{Mat}_2$. For their norms we find
\begin{equation}
C_4(\xi_1\xi_2\xi_3\xi_4)=\tfrac1{576},\quad
C_4\bigl((\xi_1\xi_4-\xi_2\xi_3)^2\bigr)=\tfrac5{12}.
\end{equation}

For $\C^{\oplus N}$ the factors in \eqref{eq:CN} form the rows of an $N\times N$ array whose rows and columns are permutations. Hence
\begin{equation}
C_N(\xi_1\cdots\xi_N)=\frac{1}{(N!)^N}\sum_{\text{Latin squares}}\ \prod_{\text{columns}}\operatorname{sign}.
\end{equation}
The statement that this sum does not vanish for every even $N$ is the column-sign form of the conjecture of Alon and Tarsi \cite{Alon:1992}, which is equivalent to the original one by the result of Huang and Rota \cite{Huang:1994}. The conjecture is proven for $N=p\pm1$, where $p$ is an odd prime \cite{Drisko:1997,Glynn:2010}. The relation to invariant theory was studied in \cite{Kumar:2015,Kumar:2015b,Burgisser:2017}.

For general $N$ consider the basis $n_\alpha^{-1/2}E^{(\alpha)}_{ij}$ of rescaled matrix units. The structure tensor is real in this basis, and its three contractions with itself over two pairs of indices are unit matrices. By the Kempf-Ness theorem \cite{Kempf:1979} it has a closed $SL(N)^3$ orbit. Hence there is a homogeneous invariant polynomial $\mathcal J$ of some degree $d$ with $\mathcal J(I)\neq0$. This argument does not give $\mathcal J$ explicitly, but by \eqref{eq:closed} it satisfies
\begin{equation}
\frac Nd\log\frac{\mathcal J(E^{\Bh})}{\mathcal J(I)}=\Tr_I\Bh.
\end{equation}

\bibliography{refs}

\end{document}